%% file: main-arxiv.tex
\documentclass[reprint,prapplied,superscriptaddress,amsmath,amssymb,aps,longbibliography]{revtex4-2}

\usepackage{graphicx}%
\usepackage{dcolumn}%
\usepackage{bm}%
\usepackage{color}
\usepackage{xr}
\usepackage{xcolor}
\usepackage{siunitx}
\usepackage{multirow}
\usepackage[colorlinks]{hyperref}
\usepackage{epsfig}
\usepackage{epstopdf}
\hypersetup{%
	plainpages=true,
	breaklinks=true,
	hypertexnames=false,
	pageanchor=true,
	colorlinks=true,
	linkcolor={blue},
	citecolor={blue},
	urlcolor={blue},
	anchorcolor={black}
}

\graphicspath{{figures/}}

\newcommand{\fl}[1]{}
\newcommand{\figcaption}[3]{\caption{#3}\label{fig:#2}}

\begin{document}

\title{Demountable microwave links between multiqubit superconducting processors}

\affiliation{College of Computer Science and Technology, National University of Defense Technology, Changsha 410073, China}
\affiliation{Institute of Physics, Chinese Academy of Sciences, Beijing 100190, China}
\affiliation{Key Laboratory of Low-Dimensional Quantum Structures and Quantum Control of Ministry of Education, Department of Physics and Synergetic Innovation Center for Quantum Effects and Applications, Hunan Normal University, Changsha 410081, China}
\affiliation{Institute of Modern Physics, Northwest University, Xi'an 710127, China}

\author{Shun Hu}
\affiliation{College of Computer Science and Technology, National University of Defense Technology, Changsha 410073, China}

\author{Bo Ren}
\affiliation{College of Computer Science and Technology, National University of Defense Technology, Changsha 410073, China}

\author{Yu Yan}
\email{yanyu@iphy.ac.cn}
\affiliation{Institute of Physics, Chinese Academy of Sciences, Beijing 100190, China}
\affiliation{Institute of Modern Physics, Northwest University, Xi'an 710127, China}

\author{Zhaohua Yang}
\email{zhaohuayang@quanta.org.cn}
\affiliation{College of Computer Science and Technology, National University of Defense Technology, Changsha 410073, China}

\author{Shichuan Xue}
\affiliation{College of Computer Science and Technology, National University of Defense Technology, Changsha 410073, China}

\author{Zhida Zhang}
\affiliation{College of Computer Science and Technology, National University of Defense Technology, Changsha 410073, China}

\author{Zhongcheng Xiang}
\affiliation{Institute of Physics, Chinese Academy of Sciences, Beijing 100190, China}

\author{Zhihui Peng}
\affiliation{Key Laboratory of Low-Dimensional Quantum Structures and Quantum Control of Ministry of Education, Department of Physics and Synergetic Innovation Center for Quantum Effects and Applications, Hunan Normal University, Changsha 410081, China}

\author{Dongning Zheng}
\affiliation{Institute of Physics, Chinese Academy of Sciences, Beijing 100190, China}

\author{Xiang Fu}
\affiliation{College of Computer Science and Technology, National University of Defense Technology, Changsha 410073, China}

\author{Mingtang Deng}
\email{mtdeng@nudt.edu.cn}
\affiliation{College of Computer Science and Technology, National University of Defense Technology, Changsha 410073, China}

\date{\today}

\begin{abstract}
\input{abstract}
\end{abstract}

\maketitle

\input{main-body}

\bibliography{references}

\onecolumngrid
\appendix
\setcounter{section}{0}
\setcounter{subsection}{0}

\renewcommand{\thesection}{S\arabic{section}}
\setcounter{equation}{0}
\renewcommand{\theequation}{S\arabic{equation}}
\setcounter{table}{0}
\renewcommand{\thetable}{S\arabic{table}}

\vspace*{1mm}
\section*{Supplemental Material}

\input{supp-body}
\end{document}

%% file: abstract.tex
Demountable links could simplify module replacement in superconducting processors, but their joints can introduce additional loss compared with fixed all-superconducting links. Understanding how to operate such loss-dominated channels is therefore important for practical modular architectures. Here we built demountable microwave links between multiqubit superconducting processors. The joints in this implementation contain normal-metal components, making the channel lossy. We performed and compared double-swap, resonant hybrid, and detuned hybrid transfer protocols through the lossy channels. Detuning both qubits from the bus reduces its occupation and increases the maximum transfer efficiency relative to resonant hybrid operation, at the cost of a longer gate. A three-state model reproduces the measured transfer maps and explains the competition between reduced bus-induced loss and the additional qubit relaxation accumulated during the longer gate. In the relaxation-only limit, the model also determines the gain boundary, onset, and gate-time cost for detuning-enhanced transfer. These results quantify the loss penalty of the present joints and provide experimentally grounded guidance for protocol selection in demountable and other loss-dominated quantum interconnects.

%% file: main-body.tex
Fault-tolerant quantum computing is expected to require millions of physical qubits~\cite{gidney2021}. Scaling a monolithic processor to this size is difficult because larger chips complicate wiring and packaging~\cite{vahidpour2017}, increase substrate-mode crowding~\cite{mcconkey2018,huang2021}, and reduce fabrication yield~\cite{paraskevopoulos2026}. Modular architectures address these constraints by distributing qubits among smaller chips. Their feasibility, however, depends on intermodule links that provide both reliable quantum operations and the connectivity required by the error-correcting code. In particular, stabilizers spanning multiple modules require couplings across module boundaries~\cite{higgott2026}. Intermodule links therefore contribute directly to both processor connectivity and operational errors.

\begin{figure*}[!t]
\fl{1}
\centerline{\includegraphics[width=0.98\textwidth]{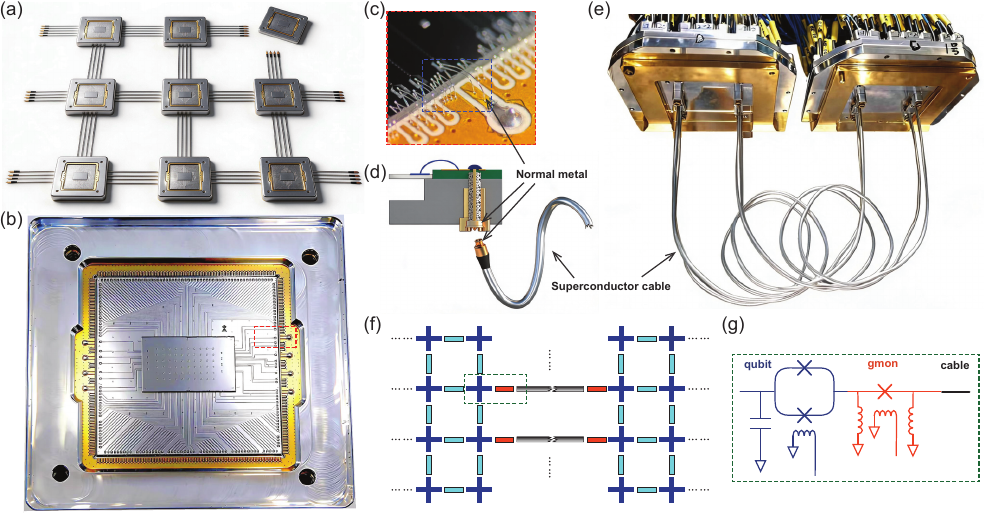}}
\figcaption{16}{1}
{Demountable superconducting interconnects between multiqubit modules. (a) Rendered illustration of a modular network in which detachable cables allow individual modules to be replaced without disturbing the remaining modules. (b) Single-module package containing a superconducting quantum chip assembled in a flip-chip configuration. (c) Wire bonds from the chip to the printed circuit board (PCB), corresponding to the red box in (b). (d) Schematic cross-section of the joint between the PCB and the coaxial connector. The connector and PCB metallization remain in the normal state at the operating temperature. (e) Two modules mounted in the cryostat and connected by four 52.5~cm superconducting coaxial cables. (f), (g) On-chip routing and the equivalent circuit of one coupling unit. Tunable couplers (light blue) link neighboring qubits (dark blue), and gmons (orange) link selected edge qubits to external cables through on-chip waveguides (grey). The green box in (f) marks the unit shown in (g).}
\end{figure*}

Superconducting cable links have progressed substantially in both length and processor complexity. Early demonstrations connected individual qubits over approximately 0.9--1~m of coaxial cable~\cite{kurpiers2018,campagne2018}. Subsequent implementations connected two three-qubit nodes through 1~m of NbTi coaxial cable~\cite{zhong2021}, and two chips through a 64~m Al link~\cite{qiu2023}. These results establish cable-based communication between increasingly complex modules. However, the wire bonds and pressure contacts used in these implementations are fixed during assembly. Replacing or upgrading a module therefore requires disturbing the intermodule connections, which limits the serviceability of the processor.

Demountable links address this limitation by allowing individual modules to be disconnected, replaced, or upgraded without disturbing the remaining modules~\cite{mollenhauer2025}. A detachable 7.3~cm cable link has achieved 99\% SWAP transfer with a fast pump scheme~\cite{mollenhauer2025}. A 13.5~cm plug-and-play bosonic link has subsequently reached $Q=1.7\times10^6$ and 98.2\% transfer~\cite{huang2026}. These demonstrations establish the performance achievable with such links, but each connects only one qubit per module. Demountable links between multiqubit processors, with multiple communication channels available on each chip, remain to be demonstrated.

Mechanical demountability alone is insufficient if the cable introduces excessive loss. In a coaxial link, one standing mode of the cable acts as the communication bus. When this mode relaxes faster than the qubits, its population during transfer becomes a major source of error. The double swap transfers the excitation completely into the bus before retrieving it~\cite{tianwang2010,wangclerk2012}. The hybrid protocol instead opens both qubit-bus couplings simultaneously and can reduce the average bus population~\cite{wangclerk2012}. Detuning both qubits from the bus can suppress bus participation further~\cite{majer2007,burkhart2021,mollenhauer2025}, but it also lengthens the gate and increases exposure to qubit decoherence. Qubit decoherence can also depend on temporal noise correlations~\cite{zhang2025learning}. A useful detuning strategy must therefore balance reduced bus-induced loss against the cost of slower transfer.

Here we built demountable superconducting coaxial links between two 60-qubit processors, with four communication qubits on each chip. Each 52.5~cm cable can be disconnected and reconnected by hand. The present study focuses on the operation of a single interchip communication channel, and processes involving multiple qubits on each chip are outside its scope. We characterized the multimode spectrum and coherence of this channel. The measurements show that relaxation of the selected bus mode, which occurs tens of times faster than qubit relaxation, dominates the transfer loss. We compared double-swap and resonant hybrid transfer and then detuned both qubits from the bus during hybrid operation. The detuned protocol achieves a higher maximum transfer efficiency than resonant operation, although it requires a longer gate. A three-state model reproduces the measured transfer maps and the population outside the two qubits. It explains the improvement through reduced bus occupation and identifies the regime of qubit and bus relaxation rates in which detuning provides a net gain. The model also determines the gain onset and its gate-time cost in the relaxation-only limit and places the measured device relaxation rates within the corresponding predicted gain region.

The modular superconducting processor measured in this work consists of two separate chips that are linked by superconducting cables. Each chip hosts 60 frequency-tunable transmon qubits arranged in a $10\times6$ grid [Fig.~\ref{fig:1}(b)], and the coupling strength between neighboring qubits is controlled by tunable couplers [Fig.~\ref{fig:1}(f)]. Each cable joins two communication qubits, one at the edge of each chip, both coupled to on-chip waveguides through gmons~\cite{chen2014}, which tune the coupling between each qubit and its cable, as in Refs.~\cite{qiu2023,qiu2026} [Fig.~\ref{fig:1}(g)]. The waveguides are wire-bonded to printed circuit boards (PCBs), which are in turn adhesively bonded to CSMP push-on coaxial connectors with silver-filled epoxy [Fig.~\ref{fig:1}(c)]. Both the connectors and the PCB metallization are made of normal metal [Fig.~\ref{fig:1}(d)]. Each cable is a 52.5~cm aluminum coaxial line, measured end to end including its two connectors [Fig.~\ref{fig:1}(e)]. The chips were measured in the same setup as in Ref.~\cite{wu2025telegraph}.

We first characterized the basic properties of the channel, taking one of the four links as an example. The qubits at its two ends are denoted by $Q_a$ and $Q_b$. Their couplings to the channel, $g_a$ and $g_b$, are controlled by the gmons $G_a$ and $G_b$, respectively [Fig.~\ref{fig:1}(g)]. The channel forms a multimode cavity with a free spectral range $f_{\rm FSR}$. In the qubit $f_{01}$ spectrum, coupling between the qubit and the cavity modes produces avoided crossings as the qubit is tuned through successive bus modes, each with a splitting of $2g_n/(2\pi)$, where $g_n$ is the qubit-mode coupling for mode $n$. Three such crossings are resolved in Fig.~\ref{fig:2}(a), with magnified views shown in Figs.~\ref{fig:2}(b)--(d). The measured frequency spacing between adjacent modes is approximately $213$~MHz, consistent with the free spectral range expected for the coaxial line.

Varying the gmon bias current or voltage tunes the qubit-mode coupling strength. To extract the coupling, we measured vacuum Rabi oscillations between $Q_a$ and the bus mode (the $n=19$ mode) at each $G_a$ bias and fitted the resulting data. The bias dependence of the extracted coupling is summarized in Fig.~\ref{fig:2}(e). Representative measurements show strong coupling with $g/2\pi=20.8$~MHz [Fig.~\ref{fig:2}(f)], near shutoff [Fig.~\ref{fig:2}(g)], and coupling with the opposite sign, $g/2\pi=-2.8$~MHz [Fig.~\ref{fig:2}(h)]. Since $g/(2\pi f_{\rm FSR})\lesssim0.1$, we adopted a single-mode approximation for the qubit-mode interaction~\cite{hezhang2025}.

\begin{figure}[!t]
\fl{2}
\centerline{\includegraphics[width=\columnwidth]{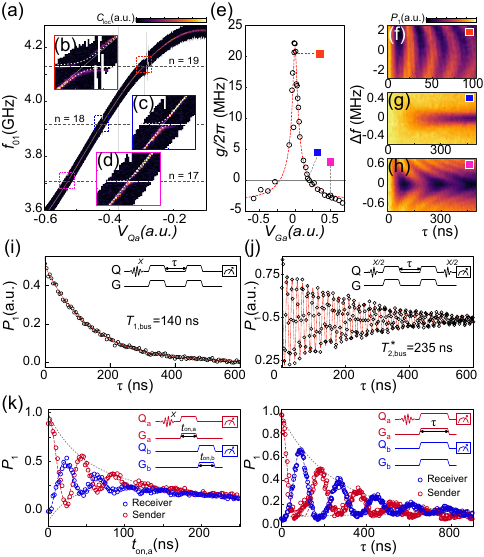}}
\figcaption{8}{2}{Characterization of the multimode link and the two transfer protocols. (a) Spectroscopy of $Q_a$. The solid line traces $f_{01}$, and the dashed lines indicate bus modes separated by $f_{\rm FSR}\approx213$~MHz. Avoided crossings occur as $Q_a$ is tuned through successive bus modes. (b)--(d) Magnified views of the crossings at $n=19$, 18, and 17, using the same axes as (a). The respective splittings, obtained from simultaneous fits to both branches, are $2g_n/(2\pi)=11.7$, 6.4, and 3.0~MHz. The color scale in (a)--(d) is the local contrast $C_{\rm loc}$ defined in the Supplemental Material. (e) Coupling between $Q_a$ and the $n=19$ mode as a function of the $G_a$ bias, extracted from vacuum Rabi oscillations. The dashed curve is the gmon calibration model. (f)--(h) Representative vacuum Rabi oscillations at the $G_a$ bias voltages marked by the colored squares in (e). These measurements determine $|g|$; the sign reversal in (e) is assigned by the gmon calibration. (i), (j) Energy-relaxation and Ramsey measurements of the $n=19$ bus mode, using $Q_b$ as a probe. (k) Population dynamics for the sequential double swap. The duration $t_{\rm on,a}$ controls the loading of the excitation into the bus, while the unloading duration is fixed at $t_{\rm on,b}=72$~ns. Colored dashed curves show a fit using the three-state model including pure dephasing, and the grey curves indicate the corresponding oscillation envelope. (l) Population dynamics for resonant hybrid transfer with both gmons opened simultaneously. Dashed curves show a joint fit to the sender and receiver populations, yielding $g_{\rm eff}/2\pi=5.61$~MHz.}
\end{figure}

The channel mode was characterized using the coupled qubits as probes. The energy relaxation and Ramsey dephasing times of $Q_a$ and $Q_b$ are summarized in Table~\ref{tab:device} of the Supplemental Material. We used $Q_b$ to measure the energy relaxation time $T_{1,\rm bus}$ and Ramsey dephasing time $T_{2,\rm bus}^*$ of the cavity mode. Fits to the relaxation and Ramsey data in Figs.~\ref{fig:2}(i) and~\ref{fig:2}(j) give $T_{1,\rm bus}=140$~ns and $T_{2,\rm bus}^*=235$~ns, respectively. The proximity of $T_{2,\rm bus}^*$ to the lifetime limit $2T_{1,\rm bus}=280$~ns indicates that the mode decoherence is dominated by energy relaxation. The mode lifetime is considerably shorter than that reported by Zhong et al.~\cite{zhong2021}, possibly because of the normal-metal joints. At the mode frequency of $4.129$~GHz, the quality factor is $Q=\omega T_{1,\rm bus}\approx3.6\times10^3$, corresponding to a one-pass energy loss of $1-e^{-\pi n/Q}\approx1.6\%$, which is similar to the value reported in Ref.~\cite{kurpiers2018}. 

Having characterized the channel loss, we next investigated its effect on state transfer through the bus mode. We compared two transfer protocols, the double swap and the hybrid protocol. In both protocols, a single excitation was transferred from $Q_a$ to $Q_b$, and the receiver population $P_R$ at the end of the sequence was used to quantify the transfer efficiency. We also recorded the sender population $P_S$ as a reference. $G_a$ and $G_b$ were controlled by flattop pulses in both protocols.

\begin{figure*}[!t]
\fl{3}\centerline{\includegraphics[width=0.98\textwidth]{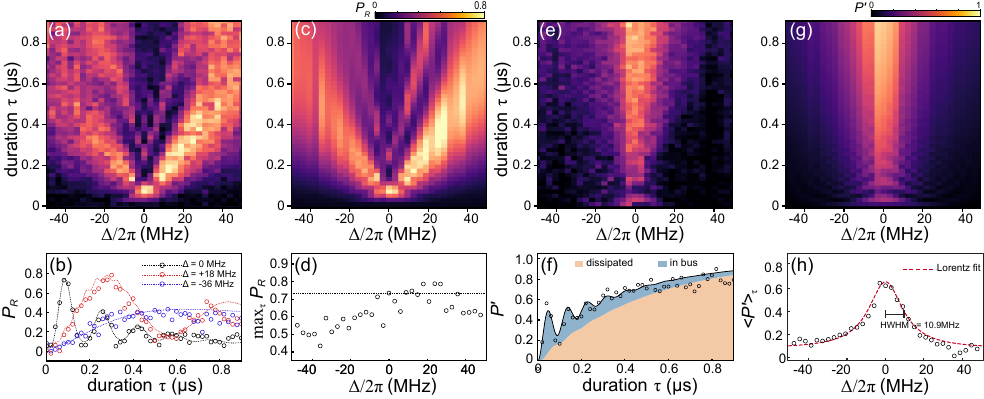}}
\figcaption{16}{3}{Detuning-dependent hybrid transfer and the population outside the two qubits. (a) Measured receiver population $P_R$ versus gate time $\tau$ and detuning $\Delta$. (b) Representative line cuts at $\Delta/2\pi=0$, $+18$, and $-36$~MHz, with model fits shown by dotted curves. The fitted resonant maximum occurs at $\tau\simeq85$~ns. (c) Corresponding model map on the same color scale as (a). (d) Maximum measured $P_R$ at each detuning. The dotted line marks the resonant value of $73.5\%$. (e)--(h) Population outside the two qubits, $P^\prime=1-P_S-P_R$. (e), (g) Measured and model maps of $P^\prime$, respectively, on a common color scale. (f) Model decomposition of $P^\prime$ at resonance into the bus population $P_b$ (blue) and the lost population $P_{\rm loss}$ (orange). The solid curve shows their sum. (h) Gate-time-averaged measured $P^\prime$ versus $\Delta$, with a free Lorentzian fit shown by the dashed curve.}
\end{figure*}

The double swap provides a direct implementation of state transfer. The excitation is first swapped from the sender $Q_a$ into the cavity mode and then from the mode into the receiver $Q_b$, following the pulse sequence shown in Fig.~\ref{fig:2}(k). Both swaps were performed with the corresponding qubit on resonance with the cavity mode, using coupling strengths of $12.1$~MHz for $Q_a$ and $3.9$~MHz for $Q_b$. As shown in Fig.~\ref{fig:2}(k), $P_R$ and $P_S$ oscillate in antiphase during the transfer. The receiver population $P_R$ reaches its first maximum of $53\%$ at $t_{\rm on,a}=24$~ns.

In the hybrid transfer protocol, we excited the sender qubit $Q_a$ and then opened $G_a$ and $G_b$ simultaneously. Unlike the double swap, the hybrid protocol uses matched qubit-mode couplings (see SM, Sec.~\ref{sec:crossover}). We set both $g_a/2\pi$ and $g_b/2\pi$ to approximately $4$~MHz. As shown in Fig.~\ref{fig:2}(l), the hybrid protocol achieves a maximum transfer efficiency of approximately $66\%$, compared with $53\%$ for the double swap.

The higher efficiency of hybrid transfer can be understood from its shorter gate and lower average bus occupation in the ideal protocol model (SM, Secs.~\ref{sec:crossover} and~\ref{sec:occupation}). Because the bus decays much faster than the qubits, both features reduce the accumulated bus-induced loss. In this ideal model, the time-averaged bus population is $1/2$ for the double swap and $1/4$ for hybrid transfer.

To further reduce cavity-induced loss, we retained the hybrid protocol and detuned both qubits from the mode. The qubits were kept at a common frequency $\omega_q$, and $\Delta\equiv\omega_q-\omega_{\rm bus}$ denotes their detuning from the mode. We measured $P_R$ as a function of gate time $\tau$ and detuning $\Delta$ over a range of detunings. The resulting $P_R$ map in Fig.~\ref{fig:3}(a) displays a V-shaped transfer band over $|\Delta|/2\pi\leq48$~MHz. Representative line cuts at selected detunings are shown in Fig.~\ref{fig:3}(b), and the maximum $P_R$ at each detuning is summarized in Fig.~\ref{fig:3}(d). The highest measured transfer efficiency occurs at $\Delta/2\pi=+24$~MHz, with $P_R=78.8\%$ compared with $73.5\%$ at resonance. Reaching this maximum requires a longer gate time than resonant transfer.

\begin{figure}[!t]
\fl{4}\centerline{\includegraphics[width=\columnwidth]{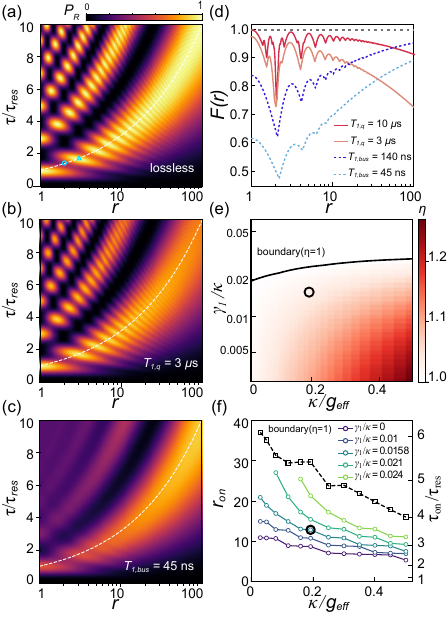}}
\figcaption{8}{4}{Conditions for detuning-enhanced transfer in the symmetric three-state model. (a)--(c) Receiver population $P_R$ versus the period ratio $r$ and normalized gate time $\tau/\tau_{\rm res}$, where $\tau_{\rm res}=\pi/g_{\rm eff}$. The maps show a lossless link, qubit relaxation only, and bus relaxation only, respectively, on a common color scale. The relaxation rates in (b) and (c) are illustrative. White dashed curves mark the shortest phase-matched gate, $\tau=\sqrt r\,\tau_{\rm res}$. The circle and triangle in (a) mark $r=2$ and $r=3$, respectively. (d) Maximum receiver population $F(r)$ for four relaxation parameter sets. The horizontal dashed line marks $F=1$. (e) Detuning gain $\eta$ versus $\kappa/g_{\rm eff}$ and $\gamma_1/\kappa$. Values with $\eta<1$ are left white. Open circles in (e) and (f) mark the measured device relaxation rates. (f) Gain onset $r_{\rm on}$ versus $\kappa/g_{\rm eff}$ for five values of $\gamma_1/\kappa$ (solid curves). The dashed curve marks $\eta=1$, and the right axis shows the gate-time cost, $\tau_{\rm on}/\tau_{\rm res}=\sqrt{r_{\rm on}}$. All panels show exact model calculations with $\gamma_{\phi,q}=0$, rather than fits to experimental data.}
\end{figure}

The enhancement at finite detuning likewise arises from the reduced participation of the cavity mode in the excitation, quantified by the time-averaged population $\langle P_b\rangle$. In the lossless matched-coupling model (SM, Sec.~\ref{sec:occupation}), the cycle-averaged bus population is given by $\langle P_b\rangle=g_{\rm eff}^2/(\Delta^2+4g_{\rm eff}^2)$, where $g_{\rm eff}=\sqrt{2}g$ is the effective coupling for matched qubit-mode couplings. The cycle-averaged bus population is maximal on resonance, where $\langle P_b\rangle=1/4$, and decreases as $|\Delta|$ increases. However, the reduction in cavity-mode participation comes at the cost of a slower transfer. In the large-detuning limit, the effective qubit-qubit exchange rate scales approximately as $g_{\rm eff}^2/(2|\Delta|)$, causing the transfer time, $\tau$, to increase with $|\Delta|$.

To quantify the transfer dynamics, we constructed a three-state model for a single excitation shared among the sender $\lvert S\rangle$, bus $\lvert b\rangle$, and receiver $\lvert R\rangle$ states. The coherent evolution is governed by the Hamiltonian (with $\hbar=1$)
\begin{equation}
H=\Delta\big(\lvert S\rangle\langle S\rvert+\lvert R\rangle\langle R\rvert\big)+g\big(\lvert S\rangle\langle b\rvert+\lvert R\rangle\langle b\rvert+\mathrm{H.c.}\big),
\end{equation}
and the system density matrix $\rho$ evolves according to the Lindblad master equation
\begin{equation}
\begin{aligned}
\dot\rho={}&-i[H,\rho]+\kappa\mathcal{D}[\lvert 0\rangle\langle b\rvert]\rho\\
&+\gamma_1\sum_{x=S,R}\mathcal{D}[\lvert 0\rangle\langle x\rvert]\rho+2\gamma_{\phi,q}\sum_{x=S,R}\mathcal{D}[\lvert x\rangle\langle x\rvert]\rho ,
\end{aligned}
\end{equation}
where $\lvert 0\rangle$ denotes the ground state and $\mathcal{D}[x]\rho\equiv x\rho x^\dagger-\tfrac12\{x^\dagger x,\rho\}$ is the Lindblad dissipator. The rates $\gamma_1=1/T_{1,q}$ and $\kappa=1/T_{1,\rm bus}$ describe qubit and bus relaxation, respectively, and $\gamma_{\phi,q}=1/T_{2,q}^*-1/(2T_{1,q})$ is the qubit pure-dephasing rate. Bus decoherence is dominated by energy relaxation [see Figs.~\ref{fig:2}(i)-(j)], and the smaller residual pure-dephasing contribution was therefore omitted from the three-state model.

We integrated the model in its nine-variable form (SM, Sec.~\ref{sec:reduction}), with $g_{\rm eff}$, $\kappa$, and $\gamma_1$ fixed, a common readout offset, and a separate $\gamma_{\phi,q}$ fitted at each detuning. The computed map in Fig.~\ref{fig:3}(c) reproduces the measured map in Fig.~\ref{fig:3}(a).

To visualize the loss associated with bus occupation, we constructed $P^\prime\equiv1-P_S-P_R$ from the measured populations underlying Fig.~\ref{fig:3}(a) and from the corresponding simulated populations underlying Fig.~\ref{fig:3}(c). The measured and simulated maps are shown in Figs.~\ref{fig:3}(e) and~\ref{fig:3}(g), respectively. Within the single-mode model, $P^\prime=P_b+P_{\rm loss}$ represents the probability that the excitation either remains in the bus or has already been lost [Fig.~\ref{fig:3}(f)]. It oscillates with $\tau$ as the bus population oscillates, while its overall magnitude decreases as $|\Delta|$ increases. The time-averaged $P^\prime$ is also well described by a Lorentzian consistent with the detuning dependence of $\langle P_b\rangle=g_{\rm eff}^2/(\Delta^2+4g_{\rm eff}^2)$ 
[Fig.~\ref{fig:3}(h)], using $g_{\rm eff}/2\pi=5.91$~MHz, the value obtained from the transfer traces and used in Fig.~\ref{fig:3}(c). Together, these observations are consistent with the physical picture that a larger $\langle P_b\rangle$ exposes the excitation to stronger bus-induced loss, while detuning suppresses this loss by reducing $\langle P_b\rangle$.

To determine when detuning improves transfer and the associated gate-time cost, we analyzed a symmetric three-state model. The model assumes matched couplings $g$, identical qubit frequencies and relaxation rates, and no pure dephasing ($\gamma_{\phi,q}=0$). In the bright-dark basis, the coherent dynamics reduce to a two-state bright-state-bus problem, with the dark state serving as a phase reference.

In this model, the bright and dark states are denoted as $\lvert B\rangle=(\lvert S\rangle+\lvert R\rangle)/\sqrt2$ and $\lvert D\rangle=(\lvert S\rangle-\lvert R\rangle)/\sqrt2$, respectively. The dark state decouples from the bus and retains the energy $\Delta$, while the bright state couples to the bus with $g_{\rm eff}=\sqrt2\,g$~\cite{wangclerk2012,teoh2025robust}. For $\Delta\geq0$, the two eigenfrequencies of the bright-state-bus block and their ratio are
\begin{equation}
\omega_\pm=\frac{\Delta\pm\sqrt{\Delta^2+4g_{\rm eff}^2}}{2},\qquad
r\equiv\frac{\omega_+}{\lvert\omega_-\rvert}.
\end{equation}
Here $r$ is also the ratio of the longer oscillation period to the shorter one.

As shown by the numerical simulation in Fig.~\ref{fig:4}(a), $P_R$ for a lossless link depends only on $r$ and the transfer duration $\tau$. Perfect transfer requires the phase reversal between the bright and dark states to coincide with an empty bus. At the shortest phase-matched gate, these two conditions are satisfied simultaneously only for odd integer values of $r$ (SM, Sec.~\ref{sec:comb}).

As illustrated in Figs.~\ref{fig:4}(b) and~(c), the qubit and bus relaxation channels dominate in opposite detuning regimes. Their competition can produce an optimal transfer efficiency at finite detuning. To quantify this behavior, we defined $F(r)\equiv\max_\tau P_R(\tau;r)$ as the best transfer efficiency at a given $r$. The resulting curves of $F(r)$ for different loss rates are shown in Fig.~\ref{fig:4}(d).

We further defined $\eta\equiv\max_{r>1} F(r)/F(1)$ as the net gain from detuning and examined its dependence on $\gamma_1$ and $\kappa$. The gain boundary is governed by the dimensionless ratios $\kappa/g_{\rm eff}$ and $\gamma_1/\kappa$ [Fig.~\ref{fig:4}(e)]. For the measured device relaxation rates specified in the Supplemental Material, $\kappa/g_{\rm eff}=0.19$ and $\gamma_1/\kappa\simeq0.016$. The exact relaxation-only model gives a gain boundary at $\gamma_1/\kappa=0.025$, placing this parameter set within the gain region (SM, Sec.~\ref{sec:criterion}).

The onset of the detuning gain is $r_{\rm on}\equiv\min\{r>1\mid F(r)>F(1)\}$, defined as the smallest $r$ for which detuning outperforms resonance. It shifts to smaller $r$ as bus loss increases and to larger $r$ as qubit loss increases [Fig.~\ref{fig:4}(f)]. For this parameter set, $r_{\rm on}=12.9$, corresponding to $\Delta/2\pi\simeq19.6$~MHz and a gate time of $3.6\,\tau_{\rm res}$.

In summary, we constructed demountable coaxial links between two 60-qubit processors and investigated state transfer on one link in a high-loss regime. The normal-metal components in the present joints make the link substantially lossier than fixed all-superconducting interconnects, and the short bus lifetime makes bus occupation a central limitation. Comparisons among double-swap, resonant hybrid, and detuned hybrid transfer show how this limitation can be partially mitigated through protocol choice. Detuning reduces bus participation and improves the maximum transfer efficiency relative to resonant hybrid operation, but the longer gate increases exposure to qubit decoherence. In the relaxation-only limit, the three-state model identifies the detuning-gain boundary, its onset, and the associated gate-time cost. These results establish the feasibility of demountable connectivity between multiqubit processors while clarifying the performance penalty imposed by the present joints. Their practical use will require lower-loss demountable contacts, particularly superconducting alternatives to the normal-metal components, together with transfer protocols selected according to the measured coupling and relaxation rates.

During the preparation of this manuscript, we became aware of an independent demonstration of four 80~cm coaxial links between two 120-qubit processors~\cite{sundaresan2026}. Their indium-to-indium pressure bonds were assembled in place and identified as potentially rematable, although no connection was remated in that work.

\section*{Data Availability}
The data that support the findings of this study are openly available in [repository name] at [DOI]. The archived package contains the raw HDF5 acquisitions, extracted data, fitted parameters, and the analysis code listed in its README.

\section*{Acknowledgments}
We thank Yang Yang and Xiaofeng Yi for assistance with the measurement setup, XinFang Zhang, Ying Hu, Ruiyang Gong, and Kai Wu for helpful discussions on device measurements, Xuyang Gu, Jian Li and Jiangbo He for assistance with chip mounting, and Dingdong Liu, Kangding Zhao, and Peng Luo for support with the measurement software.

This work was supported by the National Key R\&D Program of China (Grant No. 2024YFB4504000), the Fundamental and Interdisciplinary Disciplines Breakthrough Plan of the Ministry of Education of China (Grant No. JYB2025XDXM202), the Aid Program for Science and Technology Innovative Research Team in Higher Educational Institutions of Hunan Province, the National Natural Science Foundation of China (Grant No. 62301572), and the Innovation Research Foundation of NUDT (Grant No. 25-ZZCX-ZX-ZEHZ-03). Additional support was provided by the National Natural Science Foundation of China to ZCX (Grant No. 12574540) and to ZHP (Grant Nos. 92576206 and 92365209).

\section*{Author contributions}
BR, YY, and ZCX fabricated the chips. SH, ZHY, and SCX performed the measurements. SH, ZHY, ZDZ, ZHP, DNZ, and MTD analyzed the data. SH and ZHY performed the numerical simulations. XF led the development of the measurement software. SH, ZHY, and MTD co-wrote the manuscript with input from all authors. MTD supervised the project.

%% file: supp-body.tex

This Supplemental Material provides the experimental parameters and derivations needed to reproduce the main text. Section~\ref{sec:params} lists the measured parameters and experimental working points. Section~\ref{sec:loss} relates the performance of the transfer protocols to their bus occupation and derives the detuning dependence of the gate time and bus population. Section~\ref{sec:reduction} gives the exact open-system equations and the numerical fitting procedure used to calculate the transfer and population maps. Section~\ref{sec:criterion} specifies how the coherent transfer conditions, gain boundary, and gain onset were obtained. The analytical occupation and loss expressions provide physical interpretations, whereas the simulated maps and gain boundaries are calculated from the exact three-state dynamics unless stated otherwise.

\section{Experimental parameters and working points}
\label{sec:params}

The parameters below define the link characterized in the main text and allow the relaxation rates used in the model to be reconstructed. Qubit parameters were measured at the idle point.

\subsection{Device and bus parameters}

\begin{table}[!th]
\centering
\caption{Parameters of the link characterized in the main text.}
\label{tab:device}
\begin{tabular}{lccc}
\hline
 & $Q_a$ & $Q_b$ & Bus mode $n=19$ \\
\hline
Frequency (GHz) & 4.313 & 4.193 & 4.129 \\
$T_1$ & $7.499\pm0.029$~$\mu$s & $13.091\pm0.8$~$\mu$s & $140.2\pm1.7$~ns \\
$T_2^*$ & $897\pm11$~ns & $373.9\pm7.4$~ns & $234.5\pm9.0$~ns \\
\hline
\end{tabular}
\end{table}

The raw $P_1$ bus-relaxation trace is fitted over 0--600~ns to $d+Ae^{-t/T_{1,\rm bus}}$ with the offset $d$ left free, and the Ramsey trace is fitted over the same window to $d+Ae^{-t/T_{2,\rm bus}^*}\cos(2\pi f t+\phi)$. These fits give $T_{1,\rm bus}=140.2\pm1.7$~ns and $T_{2,\rm bus}^*=234.5\pm9.0$~ns, rounded to 140~ns and 235~ns in the main text. A full-window fit (0--995~ns for $T_1$ and 0--998~ns for $T_2^*$; the independent Quantify fit for $T_2^*$) gives $T_{1,\rm bus}=144.15$~ns and $T_{2,\rm bus}^*=234.2$~ns; the differences are 2.8\% and 0.1\%, respectively, and do not affect the conclusions. The fitted offset is subtracted only for display in Fig.~2(i). The quoted uncertainties are $1\sigma$ errors from the least-squares covariance matrices.

The $Q_a$ and $Q_b$ $T_1$ values were obtained from fits to $d+Ae^{-t/T_1}$ over 0--40~$\mu$s, and the $T_2^*$ values from fits to $d+Ae^{-t/T_2^*}\cos(2\pi f t+\phi)$ over 0--2~$\mu$s. The $Q_b$ $T_1$ uncertainty is a block-bootstrap value. The $f_{01}$ values come from separate two-tone scans, distinct from those used for the Fig.~2(e) calibration. Full fit details and raw data are in the data package.

\subsection{Transfer-protocol working points and scan consistency}

The double-swap measurement used $g_a/2\pi=12.1$~MHz and $g_b/2\pi=3.9$~MHz. The resonant hybrid measurement used $g_b/2\pi=3.9$~MHz and gave $g_{\rm eff}/2\pi=5.61$~MHz, corresponding to $g_a/2\pi=4.03$~MHz. Both protocols employed flattop gmon pulses with the qubit frequencies held fixed during transfer. The unloading pulse of the double swap had 10~ns edges and a 52~ns flat top, giving a total duration of 72~ns. The hybrid pulses used 16~ns edges.

The resonant trace in Fig.~2(l) of the main text and the resonant column of the transfer map in Fig.~3(a) were acquired in separate scans. The former used 3~ns sampling and 5120 averages per point, whereas the latter used 20~ns sampling and 1024 averages. The fitted effective couplings also differ between the two datasets, with $g_{\rm eff}/2\pi=5.61$ and $5.91$~MHz, respectively. We therefore compared the maximum receiver populations only within each dataset.

\subsection{Two-tone maps and avoided-crossing fits}

For the two-tone maps in Fig.~2(a)--(d), the measured amplitude $A$ and phase $\phi$ are combined as $Z=Ae^{i\phi}$. For each fixed bias $V$, the complex reference $z_{\rm ref}(V)$ is the median of the real and imaginary parts of the finite $Z(V,f)$ values at that bias. The contrast is $C_{\rm loc}(V,f)=|1-Z(V,f)/z_{\rm ref}(V)|$. The signal-to-noise map is $S(V,f)=[C_{\rm loc}(V,f)-\mathrm{median}_f C_{\rm loc}(V,f)]/[1.4826\,\mathrm{MAD}_f C_{\rm loc}(V,f)]$, where the median and MAD are taken over the finite frequencies at that same bias. The factor $1.4826$ is not a fit parameter: for a Gaussian variable $X$ with mean $\mu$ and standard deviation $\sigma$, $\mathrm{median}(|X-\mu|)=\Phi^{-1}(3/4)\,\sigma\approx0.67449\,\sigma$, so $1.4826=1/\Phi^{-1}(3/4)$ scales the MAD to a Gaussian-equivalent standard deviation. The conversion is exact for Gaussian data and is used as a conventional robust scale otherwise. At each fixed bias, peaks are the prominent local maxima of $S$ near each crossing, with positions refined by local parabolic interpolation; the quoted splittings use these peak positions.

The two branches in Fig.~2(b)--(d) were fitted simultaneously to $f_q(V)=f_0+kV$ and $f_\pm(V)=(f_q(V)+a)/2\pm\sqrt{((f_q(V)-a)/2)^2+g^2}$, with $f_0$, $k$, $a$, and $g$ all free. The fit used unweighted least squares; each extracted peak was assigned to the nearer branch, iterating to convergence. All 208 peak positions were used. The quoted splittings are fit results; the $n=17$ crossing is the least constrained.

\subsection{Vacuum-Rabi calibration}

For each $G_a$ bias, the vacuum-Rabi chevron was reduced to an oscillation frequency $\Omega(\Delta)$ by fitting the time-domain $P_1$ traces at fixed detuning. The resulting $\Omega(\Delta)$ was fitted to
\[
\Omega(\Delta)=\sqrt{(2g)^2+[k(\Delta-\Delta_0)]^2},
\]
where $\Omega$ is the angular oscillation frequency and $g$ is the angular coupling; the plotted frequencies are $g/2\pi$ and $\Omega/2\pi$. The fit parameters are $|g|$, $\Delta_0$, and $k$. The chevron fits determine $|g|$; the sign, including the sign change in Fig.~2(e), is assigned by the gmon calibration constrained by the measured $f_{01}(G_a)$ dependence. The dashed curve in Fig.~2(e) is the S24 calibration model; its $f_{01}$ shape is constrained by the measured $f_{01}$ track, while its amplitude and bias alignment are fitted to the measured $|g|$ points.

Both $Q_a$ and $Q_b$ T1-2D scans were first screened for chevron quality; scans with no discernible chevron were excluded from the calibration.

\subsection{Gmon calibration}

For a gmon bias $V$ in the f01 frame,
\[
\delta_{\rm ext}=kV+c,\qquad
\delta_{\rm ext}=\delta+\beta^{-1}\sin\delta,
\]
\[
f_{01}(\delta)=f_{\rm shut}\frac{(1+\alpha)\cos\delta+\beta}{\cos\delta+\beta},
\qquad
\frac{g(\delta)}{2\pi}=\frac{g_0}{2\pi}
\frac{-\cos\delta}{\cos\delta+\beta}
\sqrt{\frac{(1+\alpha)\cos\delta+\beta}{\cos\delta+\beta}},
\]
with $\beta>1$ \cite{zhong2019}. The g measurements record $V_g$; the two frames are aligned by $V=V_g+\Delta V$. The 68 $|g|$ points were weighted by their chevron-fit $R^2$ (points with $R^2\le0$ were assigned zero weight); sign priors were used where known. We scanned $k$ from 0.3 to 5.0~rad/V in 0.02~rad/V steps. At each $k$, $c$, $f_{\rm shut}$, $\alpha$, and $\beta$ were first fitted to the $f_{01}$ track, and then $g_0$ and $\Delta V$ to the $|g|$ points. Candidates with an $f_{01}$ RMS more than three times the best value were rejected; among the remaining candidates, the largest g-side $R^2$ was selected. For both qubits the f01 peak used as the initial guess was taken at the f01 minimum. No synthetic shutoff point was added.

\subsection{Double-swap fit}

For the $t_{\rm on,b}=72$~ns data in Fig.~2(k), the loading stage is described by the stage-1 three-variable reduction with populations $n_S$, $n_B$ and $v=\operatorname{Im}\rho_{Sb}$:
\[
\frac{d}{dt}\begin{pmatrix}n_S\\n_B\\v\end{pmatrix}
=
\begin{pmatrix}
-\Gamma_S&0&-2g_s\\
0&-\kappa&2g_s\\
g_s&-g_s&-\Gamma_c
\end{pmatrix}
\begin{pmatrix}n_S\\n_B\\v\end{pmatrix},
\qquad
\Gamma_c=\frac{\Gamma_S+\kappa}{2}+\gamma_\phi,
\]
with $(n_S,n_B,v)(0)=(1,0,0)$ and $\Gamma_S\ge0$. The loading-stage evolution is evaluated at the shifted time $t_{\rm on,a}-t_0$; the initial state is used for $t_{\rm on,a}\le t_0$. The fixed unloading step is absorbed into the target amplitude, while the source-side stage-2 decay is included explicitly:
\[
P_{S,\rm fit}=A_s e^{-\Gamma_S t_{\rm on,b}}n_S(t_{\rm on,a}-t_0)+y_s,
\qquad
P_{R,\rm fit}=A_r n_B(t_{\rm on,a}-t_0)+y_r.
\]
Here $g_s$ is the sender-bus coupling, $\kappa$ the bus relaxation rate, $\gamma_\phi$ the qubit pure-dephasing rate, $t_0$ the effective time origin, and $A_s,A_r$ and $y_s,y_r$ the amplitudes and baselines of the two readouts. The numerical fit values and the fit code are in the data package.

\subsection{Resonant hybrid fit}

At resonance, the joint fit of the sender and receiver populations in
Fig.~2(l) uses a single-excitation three-state model. We compare an
asymmetric version with a symmetric version. The asymmetric version has
\[
H=g_s\bigl(|S\rangle\langle b|+|b\rangle\langle S|\bigr)
+g_r\bigl(|b\rangle\langle R|+|R\rangle\langle b|\bigr),
\qquad
g_{\rm eff}=\sqrt{g_s^2+g_r^2},
\]
whereas the symmetric version sets
\[
g_s=g_r=\frac{g_{\rm eff}}{\sqrt2},\qquad
H=\frac{g_{\rm eff}}{\sqrt2}
\bigl(|S\rangle\langle b|+|b\rangle\langle S|
+|b\rangle\langle R|+|R\rangle\langle b|\bigr).
\]
In both versions,
\[
H_{\rm eff}=H-\frac{i}{2}\operatorname{diag}(\Gamma_S,\kappa,\Gamma_R),
\]
\[
\dot\rho=-i\bigl(H_{\rm eff}\rho-\rho H_{\rm eff}^\dagger\bigr)
+2\gamma_\phi\sum_{x=S,R}\mathcal D\bigl[|x\rangle\langle x|\bigr]\rho,
\qquad
\rho(0)=|S\rangle\langle S|,
\]
with $\mathcal D[x]\rho=x\rho x^\dagger-\frac12\{x^\dagger x,\rho\}$,
$P_S=\rho_{SS}$, and $P_R=\rho_{RR}$. In both versions the readouts are
\[
P_{S,\rm fit}(t)=A_s P_S(t-t_0)+y_s,\qquad
P_{R,\rm fit}(t)=A_r P_R(t-t_0)+y_r\quad(t>t_0),
\]
with $P_{S,\rm fit}=y_s$ and $P_{R,\rm fit}=y_r$ for $t\le t_0$.

For the asymmetric version, we fix $\Gamma_S=1/(7499~{\rm ns})$ and
$\Gamma_R=1/(13091~{\rm ns})$ and fit $g_{\rm eff}$, $r_g=g_r/g_s$, $t_0$,
$A_s$, $y_s$, $A_r$, $y_r$, $\kappa$, and $\gamma_\phi$. For the symmetric
version, we use the fixed inputs of the Fig.~3 map fit,
$\Gamma_S=\Gamma_R=1/(8885~{\rm ns})$ and $\kappa=1/(140~{\rm ns})$, and fit
$g_{\rm eff}$, $t_0$, $A_s$, $y_s$, $A_r$, $y_r$, and $T_\phi=1/\gamma_\phi$.
The two fits give $g_{\rm eff}/(2\pi)=5.6086$ and $5.6098$~MHz, respectively,
which agree at the quoted precision. We therefore use the symmetric model for
the subsequent fits. The asymmetric fit is retained only as a robustness
check; its fitted $r_g$ and $\kappa$ are not used further.

\section{Bus occupation and protocol-dependent loss}
\label{sec:loss}

This section relates protocol performance to the time spent by the excitation in the lossy bus. It first explains the choice of matched couplings and the advantage of resonant hybrid transfer. It then derives how detuning suppresses bus occupation while increasing the gate time.

\subsection{Resonant double-swap and hybrid transfer}
\label{sec:crossover}

For simultaneous qubit-bus couplings $g_a$ and $g_b$, we define $g_{\rm eff}=\sqrt{g_a^2+g_b^2}$. In the lossless resonant hybrid protocol, the receiver population at $t=\pi/g_{\rm eff}$ is
\begin{equation}
P_R=\frac{4g_a^2g_b^2}{g_{\rm eff}^4}.
\end{equation}
It reaches unity only for $g_a=g_b$. Matched couplings therefore maximize the population available for complete sender-to-receiver transfer. We write $g_a=g_b\equiv g$, for which $g_{\rm eff}=\sqrt2\,g$.

The two protocols differ in both gate duration and average bus occupation. For matched couplings, the ideal double swap has a total duration of $\pi/g$, and the excitation is shared equally between the qubits and the bus when averaged over the complete sequence. The resonant hybrid gate has a duration of $\pi/g_{\rm eff}$, with average qubit and bus populations of $3/4$ and $1/4$, respectively.

To first order in the relaxation rates, the corresponding loss exponents are
\begin{equation}
\varepsilon_{\rm DS}
=\frac{\pi(\gamma_1+\kappa)}{2g},
\qquad
\varepsilon_{\rm Hyb}
=\frac{\pi(3\gamma_1+\kappa)}{4\sqrt2\,g},
\label{eq:eps}
\end{equation}
where $\gamma_1$ and $\kappa$ are the qubit and bus relaxation rates. These expressions neglect pure dephasing and are not exact transfer efficiencies. Eq.~(\ref{eq:eps}) follows the loss accounting of Ref.~\cite{wangclerk2012}, in which $\lambda$ is an amplitude-decay parameter; the exponents here describe population decay and are twice as large. They show why the hybrid protocol is advantageous when bus relaxation dominates. Its shorter gate and lower bus occupation reduce the contribution of $\kappa$, which is the principal loss channel in the measured link.

\subsection{Detuned hybrid transfer}
\label{sec:occupation}

Detuning changes the same coherent dynamics and introduces a compromise between bus occupation and gate duration. For matched couplings, the bright and dark states are
\begin{equation}
|B\rangle=\frac{|S\rangle+|R\rangle}{\sqrt2},
\qquad
|D\rangle=\frac{|S\rangle-|R\rangle}{\sqrt2}.
\end{equation}
Only $|B\rangle$ couples to the bus, with matrix element $g_{\rm eff}$. For $\Delta\geq0$, the eigenfrequencies of the bright-state-bus block give
\begin{equation}
\omega_\pm=\frac{\Delta\pm\sqrt{\Delta^2+4g_{\rm eff}^2}}{2},
\qquad
r\equiv\frac{\omega_+}{|\omega_-|},
\qquad
\frac{\Delta}{g_{\rm eff}}=\frac{r-1}{\sqrt r}.
\label{eq:r}
\end{equation}
The relation $\omega_+|\omega_-|=g_{\rm eff}^2$ then gives $|\omega_-|=g_{\rm eff}/\sqrt r$. The shortest phase-matched gate time is therefore
\begin{equation}
\tau=\frac{\pi}{|\omega_-|}
=\sqrt r\,\tau_{\rm res},
\qquad
\tau_{\rm res}=\frac{\pi}{g_{\rm eff}}.
\label{eq:tau}
\end{equation}
Thus, increasing $r$ slows the transfer. In the large-detuning limit, the effective qubit-qubit exchange rate scales as $g_{\rm eff}^2/(2\Delta)$~\cite{majer2007}, and the gate time grows approximately as $\pi\Delta/g_{\rm eff}^2$. The bright-dark construction and the eigenfrequencies follow Ref.~\cite{wangclerk2012}, whose three modes are degenerate; the common detuning is the extension made here.

Averaged over a complete bright-state-bus oscillation, or over a window long compared with that oscillation, the bus population is
\begin{equation}
\langle P_b\rangle
=\frac{r}{(1+r)^2}
=\frac{g_{\rm eff}^2}{\Delta^2+4g_{\rm eff}^2}.
\label{eq:Pbar}
\end{equation}
It reaches $1/4$ on resonance and decreases as $|\Delta|$ increases. The bus population was inferred from a fit to the data in Ref.~\cite{burkhart2021}, and $r$ is related to their beamsplitter angle $\theta$ by $r=\pi/\theta-1$. Equations~(\ref{eq:tau}) and~(\ref{eq:Pbar}) contain the central trade-off of the detuned protocol. Detuning reduces exposure to bus relaxation but increases the time available for qubit relaxation and dephasing.

\section{Exact open-system dynamics}
\label{sec:reduction}

This section gives the exact nine-variable equations and the numerical fitting procedure used for the Fig.~3 maps. We abbreviate $\gamma_{\phi,q}$ as $\gamma_\phi$.

\subsection{Exact model equations}

The simulated maps require an evolution equation that retains both populations and coherences. The equations are obtained by projecting the master equation in the main text onto $\{|S\rangle,|R\rangle,|b\rangle\}$. No population-weighted decay approximation is introduced.

The nine real variables are $P_S$, $P_R$, $P_b$, and the three complex coherences written as
\begin{equation}
m_{xy}=\rho_{xy}+\rho_{yx},
\qquad
w_{xy}=i(\rho_{yx}-\rho_{xy}),
\end{equation}
with $xy=SR$, $Sb$, and $Rb$. The initial condition is $P_S=1$, with all other variables equal to zero. The populations obey
\begin{equation}
\begin{aligned}
\dot P_S&=-\gamma_1P_S-gw_{Sb},\\
\dot P_R&=-\gamma_1P_R-gw_{Rb},\\
\dot P_b&=-\kappa P_b+g(w_{Sb}+w_{Rb}).
\end{aligned}
\end{equation}
The sender-receiver coherence obeys
\begin{equation}
\begin{aligned}
\dot m_{SR}&=-(\gamma_1+2\gamma_\phi)m_{SR}
-g(w_{Sb}+w_{Rb}),\\
\dot w_{SR}&=-(\gamma_1+2\gamma_\phi)w_{SR}
+g(m_{Sb}-m_{Rb}).
\end{aligned}
\end{equation}
The qubit-bus coherences obey
\begin{equation}
\begin{aligned}
\dot m_{Sb}&=\Delta w_{Sb}-gw_{SR}-Am_{Sb},\\
\dot w_{Sb}&=-\Delta m_{Sb}
+g(m_{SR}+2P_S-2P_b)-Aw_{Sb},\\
\dot m_{Rb}&=\Delta w_{Rb}+gw_{SR}-Am_{Rb},\\
\dot w_{Rb}&=-\Delta m_{Rb}
+g(m_{SR}+2P_R-2P_b)-Aw_{Rb},
\end{aligned}
\end{equation}
where
\begin{equation}
A=\frac{\gamma_1+\kappa}{2}+\gamma_\phi.
\end{equation}
The receiver population is obtained directly as $P_R(t)$. These equations retain the coherent terms that are essential for the oscillatory transfer maps and include pure dephasing without assigning it a population-relaxation rate.

The population already dissipated into the ground state is
\begin{equation}
P_{\rm loss}=1-P_S-P_R-P_b,
\qquad
\dot P_{\rm loss}=\gamma_1(P_S+P_R)+\kappa P_b.
\end{equation}
It is distinct from the population still stored in the bus. Their sum gives the quantity constructed in the main text,
\begin{equation}
P^\prime=P_b+P_{\rm loss}=1-P_S-P_R.
\end{equation}

\subsection{Numerical fit for Fig.~3}

For the calculations in Fig.~3, we fixed $g/2\pi=4.181$~MHz
($g_{\rm eff}/2\pi=5.913$~MHz), $T_{1,\rm bus}=140$~ns, and the scale to
unity; the qubit relaxation rate is given below. At $\Delta=0$, the common
readout offset and $\gamma_\phi(0)$ were fitted by least squares to the full
$P_R$ trace, giving $T_\phi(0)=183.5$~ns and offset $=0.03208$. The offset was
then held fixed, and for each remaining detuning $\gamma_\phi$ was chosen to
match the measured maximum $P_R$. The bus pure-dephasing rate was omitted.

Because the symmetric model assumes identical relaxation rates, a single $\gamma_1$ is used for both qubits. Its value, $\gamma_1=1/(8.9~\mu\mathrm{s})$, follows from the constant term $C=0.0506$ of the Lorentzian fit in Fig.~3(h) of the main text as $\gamma_1=2C/T$ with $T=900$~ns. The two measured lifetimes ($7.5$ and $13.0~\mu$s, Table~\ref{tab:device}) bracket this value, and either of them leaves $\gamma_1/\kappa$ below the gain boundary of 0.025 (Sec.~\ref{sec:criterion}); the gain conclusion therefore does not depend on this choice.

The free Lorentz fit to the time-averaged measured $P^\prime$ in
Fig.~3(h) gives a HWHM of $10.93$~MHz, which corresponds to
$g_{\rm eff}/2\pi=5.46$~MHz if HWHM\,$=2g_{\rm eff}$. The transfer-trace
value used for the map is $g_{\rm eff}/2\pi=5.91$~MHz; its
$2g_{\rm eff}/2\pi=11.82$~MHz is 0.89~MHz above the fitted HWHM.
For Fig.~3(h), the average is the unweighted mean over all 46 measured
delay points (0--900~ns) at each detuning.

\section{Coherent transfer conditions and detuning gain}
\label{sec:criterion}

This section explains the transfer pattern in the lossless limit and specifies the numerical procedure used for the gain boundary and onset in Fig.~4. The approximate loss exponent is retained only as a physical interpretation. The plotted boundaries are obtained from the exact dynamics of Sec.~\ref{sec:reduction}.

\subsection{Complete transfer at the shortest phase-matched gate}
\label{sec:comb}

At $\tau=\pi/|\omega_-|$, the bright-state amplitude is reversed relative to the dark-state amplitude. Complete transfer additionally requires the bus to be empty. With $\Omega=\omega_+-\omega_-$,
\begin{equation}
\Omega\tau=\pi(1+r),
\qquad
\Delta\tau=\pi(r-1).
\end{equation}
The two requirements coincide at this shortest gate only for odd integer values of $r$. For integer $r$, the lossless receiver population at $\tau$ is
\begin{equation}
P_R(\tau)=
\begin{cases}
1, & r\ \mathrm{odd},\\[3pt]
\left(\dfrac{r}{1+r}\right)^2, & r\ \mathrm{even}.
\end{cases}
\label{eq:comb}
\end{equation}
This result explains the alternating maxima and minima in Fig.~4(a). An even-integer minimum is a phase-matching effect rather than an additional loss channel. The same condition underlies the periodic return of the bus to vacuum in Ref.~\cite{burkhart2021}; equivalently, $N$ beamsplitter operations of angle $\theta=\pi/(2N)$ correspond to $r=2N-1$.

\subsection{Loss estimate, gain boundary, and onset}
\label{sec:boundary}

Weighting the qubit and bus relaxation rates by their respective populations gives the estimate
\begin{equation}
\Gamma_{\rm eff}
=\gamma_1\left(1-\langle P_b\rangle\right)
+\kappa\langle P_b\rangle.
\label{eq:GammaEff}
\end{equation}
For the relaxation-only model, the corresponding gate exponent is
\begin{equation}
\varepsilon(r)
=\Gamma_{\rm eff}\tau
=\frac{\pi\sqrt r}{g_{\rm eff}}
\left[\gamma_1+(\kappa-\gamma_1)\frac{r}{(1+r)^2}\right].
\end{equation}
The term proportional to $\gamma_1$ increases with gate duration, whereas the bus contribution decreases at sufficiently large $r$. Their competition explains why a finite detuning can provide the lowest loss. This first-order exponent is not used to calculate the exact boundaries.

For the numerical calculations, we defined
\begin{equation}
F(r)=\max_\tau P_R(\tau;r),
\qquad
\eta=\frac{\max_{r>1}F(r)}{F(1)},
\qquad
r_{\rm on}=\min\{r>1\mid F(r)>F(1)\}.
\end{equation}
At each value of $r$, Eq.~(\ref{eq:r}) determines $\Delta$, and $P_R$ is calculated from the exact equations with $\gamma_\phi=0$. The gain boundary is obtained by varying $\gamma_1/\kappa$ at fixed $\kappa/g_{\rm eff}$ until $\eta=1$. For the measured link, $\kappa/g_{\rm eff}=0.19$, and this procedure gives the boundary $\gamma_1/\kappa=0.025$. The same maximization gives $r_{\rm on}=12.9$. The onset identifies where detuning first exceeds the resonant optimum and need not coincide with the detuning of the global maximum.

\subsection{Parameters used in Fig.~4}
\label{sec:fig4params}

All calculations in Fig.~4 of the main text use $\gamma_\phi=0$. The measured-link point in panels (e) and (f) of Fig.~4 uses $g_{\rm eff}/2\pi=5.91$~MHz, $T_{1,\rm bus}=140$~ns, and $T_{1,q}=8.9~\mu$s. The illustrative calculations in panels (a)-(d) of Fig.~4 use a common $g_{\rm eff}/2\pi=5.0$~MHz reference. The maps in panels (b) and (c) use $T_{1,q}=3~\mu$s with $\kappa=0$ and $T_{1,\rm bus}=45$~ns with $\gamma_1=0$, respectively. Panel (d) additionally uses $T_{1,q}=10~\mu$s and $T_{1,\rm bus}=140$~ns for the corresponding qubit-limited and bus-limited curves. These parameters isolate the effects of the individual relaxation channels and are not fits to the measured link.

%% file: references.bib
@article{zhang2025learning,
  author  = {Zhang, X. and Wu, Z. and White, G. A. L. and Xiang, Z. and Hu, S. and Peng, Z. and Liu, Y. and Zheng, D. and Fu, X. and Huang, A. and Poletti, D. and Modi, K. and Wu, J. and Deng, M. and Guo, C.},
  title   = {Learning and forecasting open quantum dynamics with correlated noise},
  journal = {Commun. Phys.},
  volume  = {8},
  pages   = {29},
  year    = {2025},
  doi     = {10.1038/s42005-025-01944-2},
}

@article{wu2025telegraph,
  author  = {Wu, Z.-H. and Lei, L.-X. and Zhang, X.-F. and Xue, S.-C. and Hu, S. and Li, C. and Fu, X. and Chen, P.-X. and Lu, K. and Deng, M.-T. and Wu, J.-J.},
  title   = {Telegraph Flux Noise Induced Beating Ramsey Fringe in Transmon Qubits},
  journal = {Chin. Phys. Lett.},
  volume  = {42},
  pages   = {040501},
  year    = {2025},
  doi     = {10.1088/0256-307X/42/4/040501},
}

@article{mollenhauer2025,
  author  = {Mollenhauer, M. and Irfan, A. and Cao, X. and Mandal, S. and Pfaff, W.},
  title   = {A high-efficiency elementary network of interchangeable superconducting qubit devices},
  journal = {Nat. Electron.},
  volume  = {8},
  pages   = {610},
  year    = {2025},
  doi     = {10.1038/s41928-025-01404-3},
}

@article{sundaresan2026,
  author  = {Sundaresan, N. M. and Cotaj, N. and Kandel, Y. P. and Lewandowski, E. and Longton, C. R. and Martin, Y. and Nah, J.-W. and Pooley, K. and Sandberg, M. and Scanlon, M. and Xiong, C. and Yanev, E. S. and Abraham, D. and Antony, A. and Arena, V. and Bornman, N. and Dang, K. and Dial, O. and Guarino, C. and Haspil, G. and Hertzberg, J. and Heya, K. and Kamlapurkar, S. and Karschner, M. and Keefe, G. and Liniger, E. and Luo, L. and McConkey, T. G. and Olson, D. and Orcutt, J. and Ovchinnikov, D. and Phung, T. and Rajalingam, S. and Selvanayagam, M. and Shanks, W. and Shao, D. and Shearrow, A. and Stabile, A. and Stehlik, J. and Suttle, J. and Yau, J.-B. and Zhang, E.},
  title   = {Meter-scale quantum interconnects between large quantum processors},
  journal = {arXiv:2610.29986},
  year    = {2026},
  note    = {preprint},
}

@article{kurpiers2018,
  author  = {Kurpiers, P. and Magnard, P. and Walter, T. and Royer, B. and Pechal, M. and Heinsoo, J. and Salath{\'e}, Y. and Akin, A. and Storz, S. and Besse, J.-C. and Gasparinetti, S. and Blais, A. and Wallraff, A.},
  title   = {Deterministic quantum state transfer and remote entanglement using microwave photons},
  journal = {Nature},
  volume  = {558},
  pages   = {264},
  year    = {2018},
  doi     = {10.1038/s41586-018-0195-y},
}

@article{tianwang2010,
  author  = {Tian, L. and Wang, H.},
  title   = {Optical wavelength conversion of quantum states with optomechanics},
  journal = {Phys. Rev. A},
  volume  = {82},
  pages   = {053806},
  year    = {2010},
  doi     = {10.1103/PhysRevA.82.053806},
}

@article{wangclerk2012,
  author  = {Wang, Y.-D. and Clerk, A. A.},
  title   = {Using dark modes for high-fidelity optomechanical quantum state transfer},
  journal = {New J. Phys.},
  volume  = {14},
  pages   = {105010},
  year    = {2012},
  doi     = {10.1088/1367-2630/14/10/105010},
}

@article{campagne2018,
  author  = {Campagne-Ibarcq, P. and Zalys-Geller, E. and Narla, A. and Shankar, S. and Reinhold, P. and Burkhart, L. and Axline, C. and Pfaff, W. and Frunzio, L. and Schoelkopf, R. J. and Devoret, M. H.},
  title   = {Deterministic remote entanglement of superconducting circuits through microwave two-photon transitions},
  journal = {Phys. Rev. Lett.},
  volume  = {120},
  pages   = {200501},
  year    = {2018},
  doi     = {10.1103/PhysRevLett.120.200501},
}

@article{qiu2023,
  author  = {Qiu, J. and Liu, Y. and Hu, L. and Wu, Y. and Niu, J. and Zhang, L. and Huang, W. and Chen, Y. and Li, J. and Liu, S. and Zhong, Y. and Duan, L. and Yu, D.},
  title   = {Deterministic quantum state and gate teleportation between distant superconducting chips},
  journal = {Sci. Bull.},
  volume  = {70},
  pages   = {351},
  year    = {2025},
  doi     = {10.1016/j.scib.2024.11.047},
}

@article{qiu2026,
  author  = {Qiu, J. and Zhang, Z. and Wang, Z. and Zhang, L. and Zhou, Y. and Sun, X. and Zhang, J. and Linpeng, X. and Liu, S. and Niu, J. and Zhong, Y. and Yu, D.},
  title   = {A thermal-noise-resilient microwave quantum network up to 4 K},
  journal = {Nat. Electron.},
  volume  = {9},
  pages   = {279},
  year    = {2026},
  doi     = {10.1038/s41928-026-01581-9},
}

@article{zhong2019,
  author  = {Zhong, Y. P. and Chang, H.-S. and Satzinger, K. J. and Chou, M.-H. and Bienfait, A. and Conner, C. R. and Dumur, {\'E}. and Grebel, J. and Peairs, G. A. and Povey, R. G. and Schuster, D. I. and Cleland, A. N.},
  title   = {Violating {B}ell's inequality with remotely connected superconducting qubits},
  journal = {Nat. Phys.},
  volume  = {15},
  pages   = {741},
  year    = {2019},
  doi     = {10.1038/s41567-019-0507-7},
}

@article{zhong2021,
  author  = {Zhong, Y. and Chang, H.-S. and Bienfait, A. and Dumur, {\'E}. and Chou, M.-H. and Conner, C. R. and Grebel, J. and Povey, R. G. and Yan, H. and Schuster, D. I. and Cleland, A. N.},
  title   = {Deterministic multi-qubit entanglement in a quantum network},
  journal = {Nature},
  volume  = {590},
  pages   = {571},
  year    = {2021},
  doi     = {10.1038/s41586-021-03288-7},
}

@article{huang2021,
  author  = {Huang, S. and Lienhard, B. and Calusine, G. and Veps{\"a}l{\"a}inen, A. and Braum{\"u}ller, J. and Kim, D. K. and Melville, A. J. and Niedzielski, B. M. and Yoder, J. L. and Kannan, B. and Orlando, T. P. and Gustavsson, S. and Oliver, W. D.},
  title   = {Microwave Package Design for Superconducting Quantum Processors},
  journal = {PRX Quantum},
  volume  = {2},
  pages   = {020306},
  year    = {2021},
  doi     = {10.1103/PRXQuantum.2.020306},
}

@article{mcconkey2018,
  author  = {McConkey, T. G. and B{\'e}janin, J. H. and Earnest, C. T. and McRae, C. R. H. and Pagel, Z. and Rinehart, J. R. and Mariantoni, M.},
  title   = {Mitigating leakage errors due to cavity modes in a superconducting quantum computer},
  journal = {Quantum Sci. Technol.},
  volume  = {3},
  pages   = {034004},
  year    = {2018},
  doi     = {10.1088/2058-9565/aabd41},
}

@article{vahidpour2017,
  author  = {Vahidpour, M. and O'Brien, W. and Whyland, J. T. and Angeles, J. and Marshall, J. and Scarabelli, D. and Crossman, G. and Yadav, K. and Mohan, Y. and Bui, C. and Rawat, V. and Renzas, R. and Vodrahalli, N. and Bestwick, A. and Rigetti, C.},
  title   = {Superconducting Through-Silicon Vias for Quantum Integrated Circuits},
  journal = {arXiv:1708.02226},
  year    = {2017},
  note    = {preprint},
}

@article{higgott2026,
  author  = {Higgott, O. and Sayginel, H. and Heras, F. J. H. and He, Z. and Jochym-O'Connor, T. and Senior, A. W. and Zhang, L. M. and Edlich, T. and Spencer, J. S. and McEwen, M. and Gidney, C. and Bausch, J. and Kohli, P. and Neven, H.},
  title   = {Low-Overhead Quantum Error Correction with Boundary-Connected Planar Modules},
  journal = {arXiv:2610.03682},
  year    = {2026},
  note    = {preprint},
}

@article{gidney2021,
  author  = {Gidney, C. and Eker{\aa}, M.},
  title   = {How to factor 2048 bit {RSA} integers in 8 hours using 20 million noisy qubits},
  journal = {Quantum},
  volume  = {5},
  pages   = {433},
  year    = {2021},
  doi     = {10.22331/q-2021-04-15-433},
}

@article{burkhart2021,
  author  = {Burkhart, L. D. and Teoh, J. D. and Zhang, Y. and Axline, C. J. and Frunzio, L. and Devoret, M. H. and Jiang, L. and Girvin, S. M. and Schoelkopf, R. J.},
  title   = {Error-detected state transfer and entanglement in a superconducting quantum network},
  journal = {PRX Quantum},
  volume  = {2},
  pages   = {030321},
  year    = {2021},
  doi     = {10.1103/PRXQuantum.2.030321},
}

@article{majer2007,
  author  = {Majer, J. and Chow, J. M. and Gambetta, J. M. and Koch, J. and Johnson, B. R. and Schreier, J. A. and Frunzio, L. and Schuster, D. I. and Houck, A. A. and Wallraff, A. and Blais, A. and Devoret, M. H. and Girvin, S. M. and Schoelkopf, R. J.},
  title   = {Coupling superconducting qubits via a cavity bus},
  journal = {Nature},
  volume  = {449},
  pages   = {443},
  year    = {2007},
  doi     = {10.1038/nature06184},
}

@article{huang2026,
  author  = {Huang, H. and Zhou, J. and Cai, W. and Wang, W. and Zhou, Y. and Zhu, Y. and Hua, Z. and Xu, Y. and Sun, L. and Song, J. and Su, T. and Li, M. and Yu, H. and Zou, C.-L. and Sun, L.},
  title   = {High-performance quantum interconnect between bosonic modules beyond transmission loss constraints},
  journal = {Sci. Bull.},
  volume  = {71},
  pages   = {3544},
  year    = {2026},
  doi     = {10.1016/j.scib.2026.06.027},
}

@article{hezhang2025,
  author  = {He, Y. and Zhang, Y.-X.},
  title   = {Quantum state transfer via a multimode resonator},
  journal = {Phys. Rev. Lett.},
  volume  = {134},
  pages   = {023602},
  year    = {2025},
  doi     = {10.1103/PhysRevLett.134.023602},
}

@article{chen2014,
  author  = {Chen, Y. and Neill, C. and Roushan, P. and Leung, N. and Fang, M. and Barends, R. and Kelly, J. and Campbell, B. and Chen, Z. and Chiaro, B. and Dunsworth, A. and Jeffrey, E. and Megrant, A. and Mutus, J. Y. and O'Malley, P. J. J. and Quintana, C. M. and Sank, D. and Vainsencher, A. and Wenner, J. and White, T. C. and Geller, M. R. and Cleland, A. N. and Martinis, J. M.},
  title   = {Qubit architecture with high coherence and fast tunable coupling},
  journal = {Phys. Rev. Lett.},
  volume  = {113},
  pages   = {220502},
  year    = {2014},
  doi     = {10.1103/PhysRevLett.113.220502},
}

@article{teoh2025robust,
  author  = {Teoh, J. D. and Cottet, N. and Winkel, P. and Burkhart, L. D. and Frunzio, L. and Schoelkopf, R. J.},
  title   = {Robust quantum communication through lossy microwave links},
  journal = {arXiv:2509.18547},
  year    = {2025},
  note    = {preprint},
}

@article{paraskevopoulos2026,
  author  = {Paraskevopoulos, N. and de Bone, S. and Christophersen, M. and Storz, S. and Bozkurt, A. M. and Bargerbos, A. and Feld, S.},
  title   = {To scale up or to scale out: Evaluating space-time costs of compiled logical circuits on modular superconducting quantum processors},
  journal = {arXiv:2608.20462},
  year    = {2026},
  note    = {preprint},
}
